\documentclass[nonacm,sigconf]{acmart}

\AtBeginDocument{%
  \providecommand\BibTeX{{\normalfont B\kern-0.3em{\scshape i\kern-0.025em b}\kern-0.08em
    T\kern-0.1667em\lower.7ex\hbox{E}\kern-0.125emX}}}
\usepackage{booktabs}
\usepackage{graphicx}
\usepackage{multirow}
\usepackage{array}
\usepackage{threeparttable}
\usepackage{amsmath}
\usepackage{xcolor}
\usepackage{pifont}
\newcommand{\tick}{\ding{51}}

\graphicspath{{figures/}}

\begin{document}

\title{lit-acquisition: An Open Multi-source Multilingual Biomedical
Literature Acquisition System and Multi-Truth Coverage Study}

\author{Zhengshuai Yang}
\affiliation{%
  \institution{College of Artificial Intelligence, Hunan Agricultural University}
  \city{Changsha}
  \state{Hunan}
  \country{People's Republic of China}
}
\email{yhvguk@stu.hunau.edu.cn}

\author{Changyun Li}
\affiliation{%
  \institution{College of Artificial Intelligence, Hunan Agricultural University}
  \city{Changsha}
  \state{Hunan}
  \country{People's Republic of China}
}
\email{362330193@qq.com}
\thanks{Corresponding author.}

\author{Guihu Zhao}
\affiliation{%
  \institution{National Clinical Research Center for Geriatric Disease, Xiangya Hospital, Central South University}
  \city{Changsha}
  \state{Hunan}
  \country{People's Republic of China}
}
\email{zhaoguihu@foxmail.com}
\thanks{Corresponding author.}

\renewcommand{\shortauthors}{Yang et al.}

\begin{abstract}
Variant classification in clinical genetics (e.g., ACMG/AMP guidelines)
requires assembling evidence scattered across publisher databases, preprint
servers, regional archives, and non-English journals. We present
\textbf{lit-acquisition}, an open-source pipeline unifying 18+ heterogeneous
providers behind one acquisition interface with LLM-based cross-lingual query
translation, language-aware routing, citation-graph traversal, and
open-access-aware full-text retrieval.

We evaluate the system across three complementary truths on 43 clinical
variants: an exploratory heuristic reference set (822 papers), a pooled
10-system expansion (1,135 papers), and an independent clinical truth of
3,275 ClinVar submitter citations across 36 variants. Under a uniform
100-candidate budget, strictly nested ablation, and Holm-corrected paired
tests, the pipeline raises PubMed-only set recall from 0.269 to 0.467
($+0.198$, 95\% CI $[+0.123, +0.269]$, $p_{\text{Holm}}{=}0.0002$) on the
frozen set and from 0.262 to 0.447 ($+0.184$, $p_{\text{Holm}}{=}0.0003$) on
the pooled expansion, driven by multi-source federation ($+0.203$,
$p_{\text{Holm}}{=}0.0001$). After deterministic backfill of 300/305 unlabeled
language records (held-out accuracy 0.984), cross-lingual routing recovers 34
of 38 German/French papers (16/18 DE, 18/20 FR), whereas PubMed, PubTator~3.0,
LitVar~2.0, and every English-only or multilingual-dense baseline find at most
one.

Deconfounding and independent validation expose three critical design lessons.
First, a symmetric $2{\times}2$ factorial and dual-track ranker comparison
reveals a two-way dissociation on the frozen federated pool: exact-match
lexical ranking leads on the title-heuristic set (Recall@20 0.218 vs.\ 0.152
for \texttt{bge-reranker-v2-m3}, $p_{\text{Holm}}{=}9.9{\times}10^{-4}$),
whereas the biomedical cross-encoder MedCPT significantly outperforms lexical
ranking on ClinVar truth (0.0232 vs.\ 0.0127, $p_{\text{Holm}}{=}0.042$).
Second, on ClinVar truth, variant-normalized LitVar~2.0 (0.097) outperforms
our multilingual pipeline (0.021, $p_{\text{Holm}}{=}1.5{\times}10^{-4}$);
temporal stratification ($\ge$2020) falsifies pure temporal skew as the sole
explanation and pinpoints fixed-budget six-language dilution (M2 0.064
$\rightarrow$ M3 0.016, $p_{\text{Holm}}{=}4.4{\times}10^{-5}$), while
composing English federation with LitVar~2.0 lifts ClinVar recall to 0.149
($+0.053$ over LitVar~2.0 alone, $p_{\text{Holm}}{=}2.1{\times}10^{-7}$).
Third, abstract-level evaluation of the LLM relevance gate (120 papers) finds
96.7\% pass-through (FPR 0.967), whereas reranker-based citation gating
eliminates precision dilution ($+0.007$ to $+0.010$, $p_{\text{Holm}}{<}10^{-4}$).
We release the toolkit, frozen raw lists, and deterministic analysis scripts.
\end{abstract}

\ccsdesc[500]{Information systems~Information retrieval}
\ccsdesc[300]{Information systems~Search engine indexing}
\ccsdesc[300]{Computing methodologies~Natural language processing}
\keywords{biomedical literature, federated search, cross-lingual IR,
variant interpretation, ClinVar, evaluation methodology}

\maketitle

\section{Introduction}
\label{sec:intro}

Interpreting a genetic variant for clinical reporting under ACMG/AMP
guidelines \cite{richards2015standards} requires assembling case reports,
functional assays, and segregation studies that support criteria such as PS3
and PVS1. Relevant evidence is fragmented across biomedical indexes (PubMed,
EuropePMC), scholarly metadata registries (Crossref, OpenAlex, Semantic
Scholar), preprint servers (arXiv \cite{ginsparg1994arxiv}, bioRxiv,
medRxiv), regional non-English archives (CiNii \cite{cinii}, J-STAGE
\cite{jstage}, SciELO \cite{scielo}), and trial or data repositories
(ClinicalTrials.gov \cite{zarin2016clinicaltrials}, Zenodo \cite{zenodo}).
Curators routinely search several interfaces manually, deduplicate results by
hand, and miss non-English reports.

Existing tools address complementary slices of this workflow. NCBI LitVar
\cite{allot2018litvar,allot2023litvar2} normalizes variant nomenclature across
PubMed and PMC, and PubTator~3.0 \cite{wei2024pubtator3} adds entity and
relation indexing over the same corpus. Commercial platforms such as
Mastermind \cite{mastermind} are proprietary, while systematic-review tools
(Covidence \cite{covidence}, Rayyan \cite{ouzzani2016rayyan}) target
downstream screening. To our knowledge, no open-source system combines
multi-provider federation across preprint and regional non-English archives
with cross-lingual query routing, citation-graph expansion, and
license-aware open-access full-text acquisition.

We present \textbf{lit-acquisition}, an MIT-licensed toolkit for multilingual
biomedical literature acquisition, together with a multi-truth empirical study
that deliberately tests both where multi-source acquisition succeeds and where
it fails. Our contributions are threefold:

\begin{enumerate}
\item \textbf{Acquisition infrastructure.} A three-phase pipeline integrating
18+ providers with health-aware parallel search, canonical schema
normalization, multi-key deduplication (DOI $\rightarrow$ URL $\rightarrow$
normalized title), LLM-based cross-lingual query translation with
language-aware routing, citation-graph traversal, and open-access download
routing (Section~\ref{sec:design}).
\item \textbf{Multi-truth, deconfounded evaluation protocol.} To overcome
circularity and confounding in exploratory coverage benchmarks, we evaluate
frozen uniform-budget (100-candidate) lists across three complementary truths
on 43 clinical variants: a heuristic reference set (822 papers), a pooled
10-system expansion (1,135 papers), and an independent clinical truth of 3,275
ClinVar submitter citations across 36 variants \cite{landrum2018clinvar},
paired with a symmetric $2{\times}2$ translation$\times$ranking factorial,
dual-track SOTA comparisons, offline language backfill, and Holm-corrected
paired statistics (Sections~\ref{sec:eval}--\ref{sec:independent}).
\item \textbf{Empirical findings and architectural lessons.} Multi-source
federation drives robust set-recall gains on the heuristic and pooled sets
($+0.198$ and $+0.184$, $p_{\text{Holm}}{\le}0.0003$), and cross-lingual
routing uniquely recovers 34/38 backfilled German/French papers missed by
PubMed, PubTator~3.0, LitVar~2.0, and multilingual dense retrieval.
Conversely, independent ClinVar validation exposes a negative result for
fixed-budget six-language splitting ($-0.048$ vs.\ English federation, even on
post-2020 citations), a two-way ranker dissociation favoring biomedical
MedCPT \cite{jin2023medcpt} over lexical matching on ClinVar ($p_{\text{Holm}}{=}0.042$),
and strong complementarity between English federation and LitVar~2.0
(SetRecall 0.149 vs.\ 0.097 for LitVar~2.0 alone, $p_{\text{Holm}}{=}2.1{\times}10^{-7}$).
We also report direct measurements of citation gating, seed scaling,
abstract-level LLM relevance gating, latency, and OA download throughput
(Section~\ref{sec:downstream}).
\end{enumerate}

\section{System Design}
\label{sec:design}

\begin{figure*}[t]
  \centering
  \includegraphics[width=0.96\textwidth]{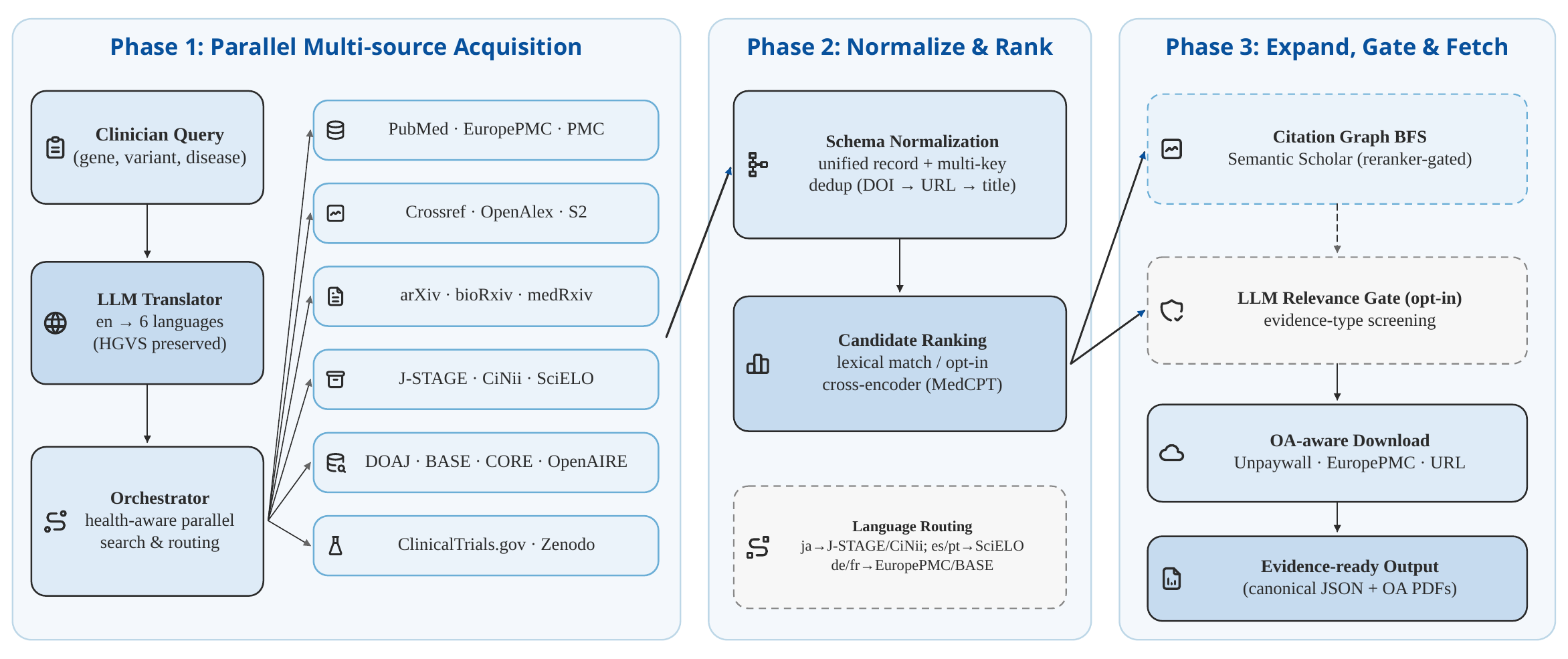}
  \caption{System architecture: three-phase acquisition pipeline integrating
  parallel multilingual search, normalization and ranking, and reranker-gated
  citation expansion with open-access download routing.}
  \Description{Three-phase system architecture diagram showing parallel
  multi-source acquisition across biomedical, scholarly, preprint, and regional
  providers, schema normalization and ranking, and citation expansion,
  optional LLM relevance gating, and open-access PDF download.}
  \label{fig:architecture}
\end{figure*}

\subsection{Architecture and Multi-source Search}
\label{sec:multisource}

lit-acquisition executes a three-phase pipeline (Figure~\ref{fig:architecture}):
(1)~\emph{Acquisition} dispatches parallel queries across providers with
health-aware prioritization; (2)~\emph{Normalization} maps heterogeneous
schemas into canonical records and deduplicates; and (3)~\emph{Post-processing
\& Retrieval} ranks candidates, optionally traverses the citation graph,
supports an opt-in LLM relevance gate, and fetches open-access full texts.

Each provider listed in Table~\ref{tab:providers} is wrapped behind a unified
request/response gateway. A sliding-window health tracker records success rate
and latency per provider and deprioritizes failing endpoints so transient API
outages degrade gracefully rather than aborting a run (scheduling resilience is
an engineering mechanism; we did not run fault-injection benchmarks).

\begin{table}[t]
\centering
\small
\begin{threeparttable}
\caption{Provider integrations: search/download capability and scope.}
\label{tab:providers}
\setlength{\tabcolsep}{3.5pt}
\begin{tabular}{@{}p{2.95cm}ccp{3.35cm}@{}}
\toprule
Provider & Search & DL & Notes \\
\midrule
PubMed (E-utilities) & \tick & --- & English-centric \\
PMC / EuropePMC & \tick & \tick & OA full text via PMCID \\
Crossref & \tick & --- & DOI registration metadata \\
OpenAlex & \tick & --- & Open scholarly index \\
Semantic Scholar & \tick & \tick & Citation graph, TLDRs \\
Unpaywall & \tick & \tick & OA status \& PDF resolution \\
arXiv & \tick & \tick & Preprints \\
bioRxiv / medRxiv & \tick & \tick & Preprints, CC-BY/CC0 \\
DOAJ & \tick & --- & OA journals \\
J-STAGE / CiNii & \tick & --- & Japanese literature \\
SciELO & \tick & --- & Latin American OA \\
BASE / CORE / OpenAIRE & \tick & --- & OA aggregators \\
ClinicalTrials.gov & \tick & --- & US public-domain trials \\
Zenodo & \tick & \tick & CERN OA, CC0 metadata \\
\bottomrule
\end{tabular}
\begin{tablenotes}
\item \tick\ = supported; --- = not provided; DL = full-text download.
\end{tablenotes}
\end{threeparttable}
\end{table}

\subsection{Normalization, Deduplication, and Ranking}

A normalization layer maps provider responses into a unified record carrying
title, authors, journal, year, DOI, PMID, language, license, and links.
Multi-key deduplication drops an incoming item if its normalized DOI, URL, or
punctuation-stripped lowercase title has already been seen, keeping the
first-seen provider record. The default lexical ranker
(\texttt{rank\_candidates}) orders deduplicated items by query-title match
strength, DOI presence, and publication recency; an opt-in neural cross-encoder
stage can re-score candidates prior to truncation.

\subsection{Cross-lingual Translation and Routing}
\label{sec:translation}

The \texttt{query\_translator} module uses an LLM
(\texttt{Qwen2.5-72B-\allowbreak Instruct} in our recorded runs; temperature
0.2, prompt SHA-256 prefix \texttt{96fe414ab84606dd}, released with the
artifacts) to translate the query into six languages
(en, zh, ja, de, fr, ru) while preserving gene symbols, HGVS variant tokens
(e.g., \texttt{p.G12D}, \texttt{c.35G>A}), and disease terms verbatim. A
language-aware routing matrix (Table~\ref{tab:routing}) maps each language to
appropriate providers: Japanese queries additionally target J-STAGE and CiNii,
Spanish/Portuguese target SciELO, and German/French target EuropePMC and
regional aggregators. In the benchmarked multilingual workflow, the uniform
per-variant candidate budget is partitioned across language channels prior to
global deduplication, a choice whose trade-off we quantify on ClinVar truth in
Section~\ref{sec:clinvar}.

\begin{table}[t]
\centering
\small
\caption{Language-aware provider routing (excerpt; PubMed E-utilities is a
first-class channel of the \texttt{en} and \texttt{auto} plans).}
\label{tab:routing}
\begin{tabular}{@{}p{1.25cm}p{6.55cm}@{}}
\toprule
Language & Routed providers \\
\midrule
en & PubMed, EuropePMC, Semantic Scholar, Crossref, arXiv, bioRxiv, medRxiv, OpenAlex, OpenAIRE, BASE, CORE, ClinicalTrials.gov, Zenodo \\
zh & Crossref, Unpaywall, OpenAlex, DOAJ, PMC \\
ja & J-STAGE, CiNii, Crossref, Unpaywall, DOAJ, PMC \\
es / pt & SciELO, Crossref, Unpaywall \\
de & Crossref, EuropePMC, Unpaywall, OpenAlex, BASE, DOAJ \\
fr & Crossref, EuropePMC, Unpaywall, OpenAlex, DOAJ, PMC \\
ru & PMC, EuropePMC, Crossref, Unpaywall, OpenAlex \\
auto & PubMed, Crossref, Semantic Scholar, Unpaywall, OpenAlex, EuropePMC, ClinicalTrials.gov, DOAJ, PMC, Zenodo \\
\bottomrule
\end{tabular}
\end{table}

\subsection{Citation Traversal, Relevance Gate, and Download}
\label{sec:download}

\textbf{Citation graph traversal} performs breadth-first search over the
Semantic Scholar citation graph starting from seed DOIs, collecting citing and
cited papers up to a configurable hop depth and paper budget to capture
relevant studies that do not share lexical query tokens.
\textbf{Relevance gating} is an opt-in LLM filter that screens candidate
records against the target clinical evidence type; we measure its abstract-level
behavior in Section~\ref{sec:downstream}.
\textbf{Download routing} resolves open-access PDFs via Unpaywall
\cite{unpaywall2018}, EuropePMC/PMC, and direct links without bypassing
paywalls; we report small-sample throughput and peak memory in
Section~\ref{sec:downstream}.

\section{Main Evaluation and Deconfounding}
\label{sec:eval}

\subsection{Reference Sets and Construct Validity}
\label{sec:goldstd}

We evaluate on 43 clinically actionable genetic variants (V001--V043) spanning
cancer (e.g., BRCA1, BRCA2, TP53, KRAS, EGFR, BRAF, PALB2, VHL),
cardiovascular (LDLR, SCN5A, MYBPC3, KCNQ1, FBN1, TTR), neurological (MECP2,
HTT, SNCA, APP), metabolic (CFTR, PAH, GBA, HFE), hematological (HBB, F8, DMD,
G6PD, JAK2), and neuromuscular/auditory genes (GJB2, SLC26A4, RYR1, FGFR3,
SMN1, DMPK), covering ACMG PS3 (14), PVS1 (6), and 23 additional variants.

\textbf{Frozen heuristic reference set (822 papers).} Candidate pools from
PubMed, EuropePMC, Crossref, and regional databases were filtered by a
documented title/publication-type heuristic (gene $+3$, variant $+5$, disease
keywords up to $+3$, case report $+2$, review $-2$, editorials excluded).
After deduplication, the set contains 822 unique papers (mean 19.1/variant,
range 4--36), initially labeled English (493), German (13), French (11), and
unknown (305).

\textbf{Construct validity.} Because this reference set is automatically scored
from titles and draws from channels overlapping the evaluated pipeline, it is
not a clinically certified gold standard. It carries two structural threats:
(i)~title-keyword circularity favoring exact lexical matchers and shared
providers, and (ii)~unknown rates of false positives and false negatives
relative to variant-level ACMG evidence. We therefore treat 822-paper metrics
strictly as \emph{relative coverage} and introduce two corrective truths: a
10-system pooled expansion (Section~\ref{sec:pooled}) and independent ClinVar
curated citations (Section~\ref{sec:clinvar}). A dual-rater clinical-genetics
blind annotation package (15 disease-stratified variants, 225 papers, target
Cohen's $\kappa{\ge}0.70$) is prepared and released with the artifacts, awaiting
human adjudication.

\subsection{Ablation Protocol, Metrics, and Statistics}
\label{sec:protocol}

We evaluate a four-stage ablation chain over all 43 variants at a uniform
per-variant budget of 100 candidates (collected sequentially on 2026-08-14 with
the LLM relevance gate disabled):

\begin{itemize}
\item \textbf{M1 (PubMed-only)}: PubMed E-utilities esearch, English query.
\item \textbf{M2 (Multi-source)}: federated providers (\texttt{auto} plan,
including PubMed), English query, no translation; recorded in provider
completion order.
\item \textbf{M3 (+Translation)}: full multilingual workflow (6 languages,
language-aware routing, deduplication, and ranking).
\item \textbf{M4 (+Citation graph, nested)}: frozen M3 list extended by
depth-1, budget-20 bidirectional Semantic Scholar traversal seeded by M3's
first DOI (299 appended items across 24 variants, 0 duplicates against M3).
\end{itemize}

Realized mean list lengths are 80.7 (M1), 100.0 (M2), 72.3 (M3, lower because
the budget splits across six language channels before deduplication), and 79.3
(M4). Nesting M4 deterministically atop frozen M3 lists guarantees
$\text{Recall@}K(\text{M4}) \ge \text{Recall@}K(\text{M3})$ for every variant
and $K$; in an archived 30-variant session (2026-08-12), re-executing keyword
search independently produced different candidate lists on 12 of 30 variants
(mean Jaccard 0.891, min 0.429, mean $|\Delta\text{SetRecall}|$ 0.022, max
0.222), confounding traversal with live-API jitter.

We report fixed-denominator Recall@$K$, Precision@$K$, F1@$K$, and nDCG@$K$
\cite{jarvelin2002cumulated} at $K{=}20$ (within every method's budget),
alongside set-level \textbf{SetRecall} and \textbf{Precision@Retrieved}
(actual list length as denominator). Aggregates report macro mean $\pm$
population std across 43 variants and micro pooled hits. Paired differences use
two-sided Wilcoxon signed-rank tests \cite{wilcoxon1945individual} with Holm
step-down control \cite{holm1979simple} within each declared test family,
matched-pairs rank-biserial correlation $r$, and 10{,}000-resample bootstrap
95\% confidence intervals (seed 42).

\subsection{Main Results and Pooled Expansion}
\label{sec:pooled}

\begin{table*}[t]
\centering
\small
\begin{threeparttable}
\caption{Main ablation results across 43 variants on the frozen 822-paper set
and the 10-system pooled expansion (1,135 papers). Fixed-denominator metrics at
$K{=}20$; set metrics over full returned lists. ``Cands'' = mean realized
candidates (min--max).}
\label{tab:main}
\footnotesize
\setlength{\tabcolsep}{4.2pt}
\begin{tabular}{@{}lccccccccc@{}}
\toprule
 & \multicolumn{6}{c}{Frozen reference set (822 papers)} & \multicolumn{2}{c}{Pooled (1,135)} & \\
\cmidrule(lr){2-7}\cmidrule(lr){8-9}
Method & Recall@20 & Prec@20 & nDCG@20 & SetRecall & Prec@Retr & Rel. & Recall@20 & SetRecall & Cands \\
\midrule
M1 PubMed-only & $0.171\pm0.173$ & $0.155$ & $0.205$ & $0.269\pm0.201$ & $0.145$ & 213 & 0.147 & 0.262 & 80.7 (5--100) \\
M2 Multi-source (recorded) & $0.153\pm0.108$ & $0.147$ & $0.164$ & $0.472\pm0.229$ & $0.087$ & 373 & 0.153 & 0.505 & 100.0 (100--100) \\
M3 +Translation & $0.276\pm0.149$ & $0.265$ & $0.301$ & $0.465\pm0.151$ & $0.132$ & 392 & 0.267 & 0.445 & 72.3 (48--100) \\
M4 +Cit.\ graph (nested) & $0.276\pm0.149$ & $0.265$ & $0.301$ & $0.467\pm0.152$ & $0.121$ & 394 & 0.267 & 0.447 & 79.3 (48--120) \\
\bottomrule
\end{tabular}
\begin{tablenotes}
\item Declared 8-test family on frozen set (Table~\ref{tab:significance});
pooled expansion adds 313 title-relevant papers across 15 variants from the
union of all 10 recorded systems (11,161 candidates).
\end{tablenotes}
\end{threeparttable}
\end{table*}

\begin{figure}[t]
  \centering
  \includegraphics[width=\columnwidth]{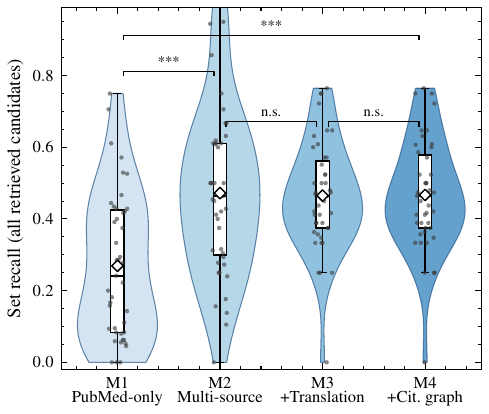}
  \caption{Per-variant SetRecall distributions (43 variants) with Holm-corrected
  paired Wilcoxon brackets ($*$: $p_{\text{Holm}}{<}0.05$; $**$: ${<}0.01$;
  $***$: ${<}0.001$; n.s.: not significant).}
  \Description{Violin and box plots showing per-variant SetRecall across M1
  through M4 with Holm-corrected paired Wilcoxon significance brackets.}
  \label{fig:ablation}
\end{figure}

\begin{figure}[t]
  \centering
  \includegraphics[width=\columnwidth]{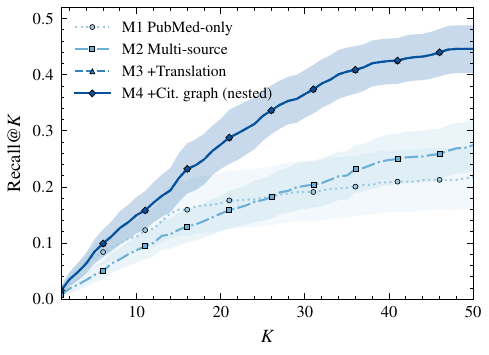}
  \caption{Mean Recall@$K$ over 43 variants with 95\% bootstrap CIs. At
  $K{=}50$, mean recall is 0.218 (M1), 0.275 (M2), and 0.446 (M3 and nested
  M4); full-list SetRecall is 0.269, 0.472, 0.465, and 0.467.}
  \Description{Line plot of mean Recall@K from K equals 1 to 50 with 95 percent
  bootstrap confidence bands for M1 through M4.}
  \label{fig:recallk}
\end{figure}

Table~\ref{tab:main}, Table~\ref{tab:significance}, and
Figures~\ref{fig:ablation}--\ref{fig:recallk} summarize the main ablation.
End to end, M4 raises SetRecall from 0.269 to 0.467 ($+0.198$, 95\% CI
$[+0.123, +0.269]$, $p_{\text{Holm}}{=}0.0002$, $r{=}0.74$), recovering 394/822
papers versus 213 for PubMed. Shallow metrics agree: Recall@20 rises by
$+0.105$ ($p_{\text{Holm}}{=}0.016$) and nDCG@50 by $+0.162$
($p_{\text{Holm}}{=}0.0004$). Multi-source federation drives the entire
set-level gain ($+0.203$, $p_{\text{Holm}}{=}0.0001$), whereas translation is
set-level neutral in aggregate ($-0.007$, n.s.) and citation traversal adds
only two relevant papers ($+0.002$, n.s.) at a significant list-level precision
penalty ($-0.011$, $p_{\text{Holm}}{<}0.0001$).

\begin{table}[t]
\centering
\small
\setlength{\tabcolsep}{2.4pt}
\begin{threeparttable}
\caption{Paired Wilcoxon tests (43 variants), Holm-corrected within the
declared 8-test family (frozen 822-paper set). SR = SetRecall, PR =
Precision@Retrieved.}
\label{tab:significance}
\footnotesize
\begin{tabular}{@{}lccccc@{}}
\toprule
Comparison & $\Delta$ & 95\% CI & $p$ & $p_{\text{Holm}}$ & $r$ \\
\midrule
M2 vs M1, SR & $+0.203$ & $[+0.128, +0.277]$ & $<.0001$ & $.0001^{**}$ & $+0.77$ \\
M3 vs M2, SR & $-0.007$ & $[-0.087, +0.069]$ & $.906$ & $1.000$ & $+0.02$ \\
M4 vs M3, SR\tnote{a} & $+0.002$ & $[+0.000, +0.004]$ & $.500$ & $1.000$ & $+1.00$ \\
M4 vs M1, SR & $+0.198$ & $[+0.123, +0.269]$ & $<.0001$ & $.0002^{**}$ & $+0.74$ \\
M4 vs M2, SR & $-0.005$ & $[-0.086, +0.071]$ & $.851$ & $1.000$ & $+0.03$ \\
M4 vs M1, Recall@20 & $+0.105$ & $[+0.035, +0.170]$ & $.004$ & $.016^{*}$ & $+0.51$ \\
M4 vs M1, nDCG@50 & $+0.162$ & $[+0.086, +0.234]$ & $.0001$ & $.0004^{**}$ & $+0.66$ \\
M4 vs M3, PR\tnote{b} & $-0.011$ & $[-0.016, -0.006]$ & $<.0001$ & $<.0001^{**}$ & $-1.00$ \\
\bottomrule
\end{tabular}
\begin{tablenotes}
\item $*$: $p_{\text{Holm}}{<}0.05$; $**$: ${<}0.01$.
\item[a] One-sided by construction; 2 non-zero pairs.
\item[b] Negative by construction when appending low-precision candidates.
\end{tablenotes}
\end{threeparttable}
\end{table}

\textbf{Pooled reference-set expansion.} To test whether fixed-pool
truncation biased the 822-paper set toward any single system, we pooled all
11,161 candidates returned by all ten recorded systems (M1--M4 and six SOTA
baselines) and re-applied the identical documented title rule. This added 313
papers across 15 variants (1,135 total). Every headline contrast survives:
M4 vs.\ M1 SetRecall $+0.184$ ($p_{\text{Holm}}{=}2.7{\times}10^{-4}$,
$r{=}+0.73$), M2 vs.\ M1 SetRecall $+0.242$ ($p_{\text{Holm}}{<}10^{-4}$,
$r{=}+0.87$), M4 vs.\ M1 Recall@20 $+0.120$ ($p_{\text{Holm}}{=}0.001$), and
nDCG@20 $+0.146$ ($p_{\text{Holm}}{=}9.7{\times}10^{-4}$).

\begin{figure*}[t]
  \centering
  \includegraphics[width=\textwidth]{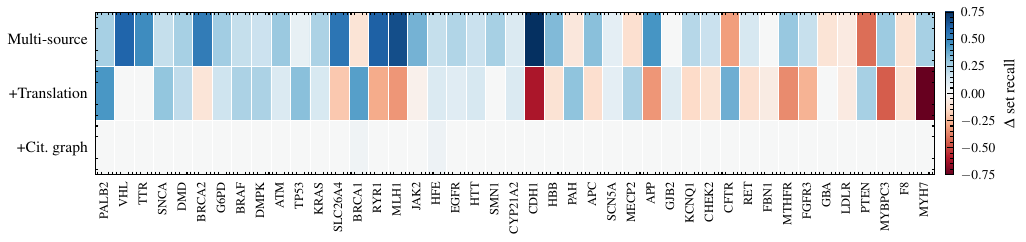}
  \caption{Per-variant SetRecall change by ablation stage (columns sorted by
  total M1$\rightarrow$M4 gain). Multi-source federation drives broad gains;
  nested citation additions are sparse and non-negative by construction.}
  \Description{Diverging heatmap of per-variant SetRecall deltas across 43
  variants for multi-source federation, translation, and nested citation
  graph stages.}
  \label{fig:components}
\end{figure*}

\begin{figure}[t]
  \centering
  \includegraphics[width=0.84\columnwidth]{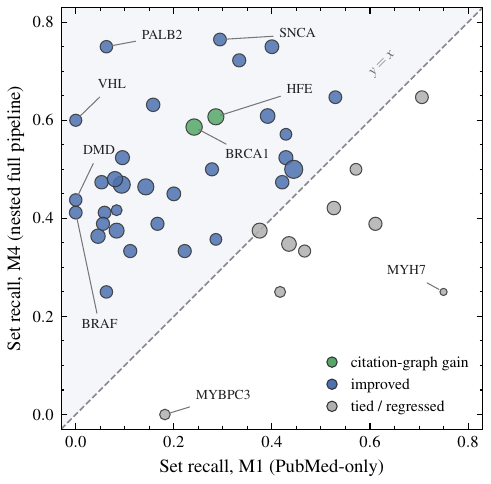}
  \caption{Per-variant SetRecall: nested M4 vs.\ PubMed-only M1 (33/43
  improved, 1 tied, 9 regressed). Marker area scales with reference-set size
  (4--36 papers); green markers denote citation-graph relevant gains (BRCA1,
  HFE).}
  \Description{Scatter plot comparing M1 PubMed-only SetRecall against nested
  M4 SetRecall across 43 variants with key genes annotated.}
  \label{fig:pervariant}
\end{figure}

\begin{figure}[t]
  \centering
  \includegraphics[width=\columnwidth]{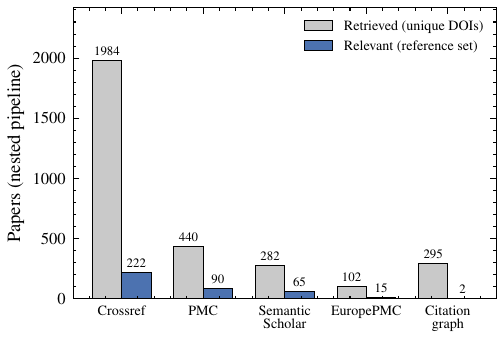}
  \caption{First-seen source attribution for nested M4 (pooled unique DOIs
  across 43 variants; deduplication keeps the first provider returning each
  record, so counts do not measure exclusive index coverage).}
  \Description{Grouped bar chart of retrieved unique DOIs and reference-set
  relevant papers by first-seen provider for nested M4.}
  \label{fig:coverage}
\end{figure}

\textbf{Per-variant stability and channel overlap.} Federation reduces
cross-variant SetRecall std from 0.201 (M1) to 0.152 (M4), improving 33/43
variants (1 tied, 9 regressing; Figures~\ref{fig:components} and
\ref{fig:pervariant}) and recovering all three zero-recall PubMed variants
(VHL $0{\rightarrow}0.60$, DMD $0{\rightarrow}0.44$, BRAF $0{\rightarrow}0.41$;
top gains include PALB2 $0.06{\rightarrow}0.75$ and SNCA
$0.29{\rightarrow}0.76$). Because deduplication retains only first-seen
providers (Figure~\ref{fig:coverage}: Crossref 222, PMC 90, Semantic Scholar
65, EuropePMC 15, citation graph 2), per-source counts cannot prove index
disjointness. However, comparing independent M1 and M4 runs reveals large
method-level complementarity: M4 finds 319 relevant papers M1 misses and M1
finds 138 M4 misses, so offline $\text{Union}(\text{M1}, \text{M4})$ reaches
SetRecall 0.646 (532/822), while $\text{RRF}(\text{M1}, \text{M4})$ ($k{=}60$)
reaches 0.646 SetRecall with 0.268 Recall@20. Within-variant residual
duplication is 1 item across 14,286 entries (0.007\%), with missing-DOI rates
of 1.5--4.1\%. Direct 50-candidate queries to EuropePMC, OpenAlex, and Crossref
on V001--V030 (collected 2026-08-13) reach at most 0.210 individually (Crossref
direct) and 0.381 fused, compared with 0.444 for M4 (0.272 for M1) on the same
30 variants, confirming that query formulation and routing matter beyond
provider overlap.

\subsection{Deconfounding M2 vs.\ M3 and Ranker Audits}
\label{sec:deconfound}

Code audit of the main ablation revealed two critical methodological confounds
that we resolve offline on the frozen pools. First, recorded M2 output
candidates in asynchronous provider completion order without deduplication or
lexical ranking, whereas M3 executed the full ranking workflow, confounding the
observed $+0.123$ Recall@20 jump (0.153 $\rightarrow$ 0.276) with ranking.
Second, a bug in the shared benchmark helper \texttt{rerank\_docs} restored
cross-encoder outputs to input order (\texttt{sorted(..., key=index)}) prior to
truncation, rendering the originally logged cross-encoder stage of S2/S3 and
offline rerank checks a no-op; we fixed the defect with a unit regression test
and recomputed every affected ranker through one cached code path.

Rebuilding both frozen pools (M2 and M3) through identical code paths yields a
symmetric $2{\times}2$ factorial (translation $\times$ ranking;
Table~\ref{tab:factorial}). Three conclusions emerge:
(i)~\textbf{Dedup + lexical ranking} is a strong independent factor, lifting M2
Recall@20 from 0.153 to 0.218 ($+0.065$, $p_{\text{Holm}}{=}9.9{\times}10^{-4}$,
$r{=}+0.78$).
(ii)~\textbf{Translation with ranking held fixed} significantly lifts shallow
Recall@20 at both the lexical rung ($+0.088$: 0.218 $\rightarrow$ 0.306,
$p_{\text{Holm}}{=}9.9{\times}10^{-4}$, $r{=}+0.75$) and the cross-encoder rung
($+0.127$: 0.152 $\rightarrow$ 0.279, $p_{\text{Holm}}{<}10^{-4}$, $r{=}+0.94$)
while leaving SetRecall unchanged ($-0.007$, n.s.).
(iii)~\textbf{The general multilingual cross-encoder (\texttt{bge-reranker-v2-m3})
degrades Recall@20 on title-only inputs} relative to exact-match lexical
ranking ($-0.066$ on M2, $p_{\text{Holm}}{=}9.9{\times}10^{-4}$; $-0.027$ on
M3, n.s.). We test whether this reflects a general-domain model limitation or
reference-set circularity using biomedical MedCPT and independent ClinVar truth
in Section~\ref{sec:medcpt}.

\subsection{Backfilled Multilingual Recovery}
\label{sec:multilingual}

Because 305 of 822 reference papers lacked provider language tags, our initial
non-English counts (13 German, 11 French) were lower bounds. We implemented a
deterministic classifier combining Unicode script detection with weighted
function/domain vocabulary and orthographic cues (English as the competing
hypothesis), calibrating thresholds on odd variants and validating on held-out
even variants: held-out accuracy is \textbf{0.984}, with non-English precision
0.933 and recall 0.933. The classifier resolves 300 of 305 unknown papers
(5 undecided) and audits 8 provider label errors (e.g., five Chinese titles
mislabeled \texttt{en}). Backfilling enlarges the annotated non-English sets
from 13 to \textbf{18 German} and 11 to \textbf{20 French} (38 total).

\begin{figure}[t]
  \centering
  \includegraphics[width=\columnwidth]{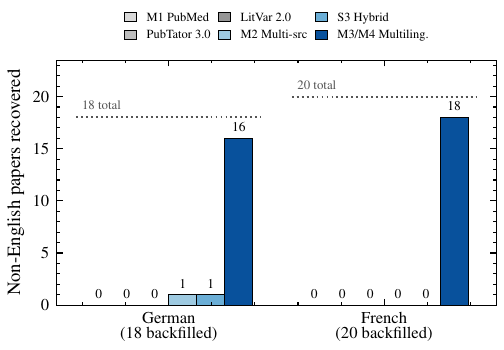}
  \caption{Non-English (German/French) reference papers recovered after offline
  language backfill (18 German, 20 French; 38 total). Every single-channel and
  English-only baseline recovers 0--1 papers, whereas cross-lingual routing
  (M3/M4) recovers 34/38.}
  \Description{Grouped bar chart showing German and French paper recovery
  across M1, PubTator 3.0, LitVar 2.0, M2, S3 Hybrid, and M3/M4.}
  \label{fig:multilingual}
\end{figure}

Figure~\ref{fig:multilingual} shows that the multilingual finding strengthens
substantially under the backfilled ground truth. Across all 38 German/French
papers, M1 (PubMed), PubTator~3.0, and LitVar~2.0 each recover \textbf{0/38};
M2 (English multi-source) and S3 (hybrid) recover \textbf{1/38} (1 German, 0
French); and M3/M4 recover \textbf{34/38} (16/18 German, 18/20 French; 21/24
pre-backfill, reaching 24/24 in an archived run). Even multilingual dense
retrieval (S6, embedding M3's exact six translations over PubMed) finds 0/24
pre-backfill because the non-English papers are absent from PubMed's top-100
candidate pools. Non-English evidence recovery is therefore a structural
\emph{channel} property closed specifically by translation-routed multi-source
acquisition.

\section{Independent Truth, Biomedical Engines, and Neural Ranking}
\label{sec:independent}

\subsection{Dual-Track SOTA and Biomedical MedCPT}
\label{sec:medcpt}

In standard single-channel evaluations, rerankers applied solely to a PubMed
pool (S1 dense \texttt{bge-m3} \cite{chen2024bgem3}, S2 cross-encoder, S5
agentic loop, S6 multilingual dense) cannot exceed M1's SetRecall (0.269) by
construction, making raw SetRecall comparisons against a 18+-provider pipeline
uninformative about ranking quality. Only S3 (PubMed relevance ranking +
\texttt{bge-m3} RRF, recorded SetRecall 0.421, Recall@20 0.271, 337/822)
approaches M4's coverage (trailing by $-0.046$, n.s., while exceeding M1 by
$+0.151$, $p_{\text{Holm}}{=}0.004$; S4 LLM expansion achieves 0.270).

To decouple \emph{candidate-pool coverage} from \emph{ranking quality} and
correct the \texttt{rerank\_docs} defect, we run a dual-track offline benchmark
applying every ranker through one cached path on two frozen pools: Track~1
(PubMed M1 pool, fixed SetRecall 0.269) and Track~2 (federated M2 pool, fixed
SetRecall 0.472), alongside the frozen M3 pool. Crucially, to test whether the
poor performance of \texttt{bge-reranker-v2-m3} in Section~\ref{sec:deconfound}
stems from domain mismatch, we also evaluate \textbf{MedCPT-Cross-Encoder}
\cite{jin2023medcpt} (trained on 255M PubMed search-log pairs) locally on the
identical title inputs across all three truths (frozen 822, expanded 1,135, and
independent ClinVar 3,275).

\begin{table*}[t]
\centering
\small
\begin{threeparttable}
\caption{Deconfounded $2{\times}2$ factorial, dual-track ranker comparison,
and biomedical MedCPT cross-encoder evaluation on identical frozen candidate
pools. Within each pool, SetRecall is constant; differences isolate ranking.}
\label{tab:factorial}
\footnotesize
\setlength{\tabcolsep}{4.5pt}
\begin{tabular}{@{}llcccccc@{}}
\toprule
 & & \multicolumn{2}{c}{Frozen 822 (43v)} & \multicolumn{1}{c}{Pooled (1,135)} & \multicolumn{2}{c}{ClinVar Truth (36v)} & \\
\cmidrule(lr){3-4}\cmidrule(lr){5-5}\cmidrule(lr){6-7}
Frozen Pool & Ranker & Recall@20 & nDCG@20 & Recall@20 & Recall@20 & nDCG@20 & SetRecall (822) \\
\midrule
\multirow{6}{*}{Track 1: M1 PubMed}
 & Recorded PubMed order & 0.171 & 0.205 & 0.147 & 0.0161 & 0.0581 & 0.269 \\
 & Pipeline lexical rank & 0.205 & 0.259 & 0.190 & 0.0190 & 0.0901 & 0.269 \\
 & \texttt{bge-m3} dense (S1) & 0.181 & 0.228 & 0.182 & \textbf{0.0272} & --- & 0.269 \\
 & \texttt{bge-reranker-v2-m3} (S2, fixed) & 0.175 & 0.206 & 0.179 & --- & --- & 0.269 \\
 & RRF(dense, order) (S3 fusion) & 0.225$^{*}$ & 0.277 & 0.208$^{**}$ & --- & --- & 0.269 \\
 & \textbf{MedCPT cross-encoder} & 0.192 & 0.240 & 0.184 & 0.0215 & \textbf{0.1022} & 0.269 \\
\midrule
\multirow{6}{*}{Track 2: M2 Federated}
 & Recorded completion order & 0.153 & 0.164 & 0.153 & 0.0164 & 0.0760 & 0.472 \\
 & Pipeline lexical rank & \textbf{0.218}$^{**}$ & \textbf{0.256} & \textbf{0.216}$^{**}$ & 0.0127 & 0.0480 & 0.472 \\
 & \texttt{bge-m3} dense (S1) & 0.172 & 0.188 & 0.178 & --- & --- & 0.472 \\
 & \texttt{bge-reranker-v2-m3} (fixed) & 0.152 & 0.163 & 0.152 & 0.0160 & --- & 0.472 \\
 & RRF(dense, order) (S3 fusion) & 0.165 & 0.184 & 0.169 & --- & --- & 0.472 \\
 & \textbf{MedCPT cross-encoder} & 0.189 & 0.202 & 0.190 & \textbf{0.0232}$^{\dagger}$ & \textbf{0.0926} & 0.472 \\
\midrule
\multirow{4}{*}{M3 Multilingual}
 & Recorded workflow order & 0.276 & 0.301 & 0.267 & 0.0120 & 0.0577 & 0.465 \\
 & Pipeline lexical rank & \textbf{0.306} & \textbf{0.342} & 0.296 & \textbf{0.0122} & 0.0508 & 0.465 \\
 & \texttt{bge-reranker-v2-m3} (fixed) & 0.279 & 0.302 & 0.276 & 0.0120 & --- & 0.465 \\
 & \textbf{MedCPT cross-encoder} & 0.306 & 0.330 & \textbf{0.298} & 0.0119 & \textbf{0.0644} & 0.465 \\
\bottomrule
\end{tabular}
\begin{tablenotes}
\item $^{*}$: $p_{\text{Holm}}{<}0.05$, $^{**}$: $p_{\text{Holm}}{<}0.01$ vs.\
recorded pool order (within track). $^{\dagger}$: MedCPT significantly
outperforms lexical ranking on ClinVar truth ($+0.0104$,
$p_{\text{Holm}}{=}0.042$; nearly doubling nDCG@20 from 0.0480 to 0.0926).
\end{tablenotes}
\end{threeparttable}
\end{table*}

Table~\ref{tab:factorial} and Figure~\ref{fig:hardening}(b) reveal a striking
\textbf{two-way ranker dissociation}:
\begin{itemize}
\item \textbf{On heuristic sets (822 and 1,135 papers)}, where membership
requires explicit title variant tokens, exact-match lexical ranking achieves
the top Recall@20 on Track~2 (0.218 vs.\ 0.152 for \texttt{bge-reranker-v2-m3}
and 0.189 for MedCPT), while MedCPT consistently outperforms
\texttt{bge-reranker-v2-m3} across all three pools and matches lexical ranking
on M3 (0.306 vs.\ 0.306 on 822; 0.298 vs.\ 0.296 on 1,135).
\item \textbf{On independent ClinVar clinical truth (36 variants)}, the ranking
order \emph{inverts}: exact-match lexical ranking degrades M2 Recall@20 from
0.0164 to 0.0127 (nDCG@20 0.0760 $\rightarrow$ 0.0480), whereas biomedical
\textbf{MedCPT significantly outperforms lexical ranking} ($+0.0104$ Recall@20,
0.0232 vs.\ 0.0127, $p_{\text{Holm}}{=}0.042$; nDCG@20 0.0926 vs.\ 0.0480),
while on Track~1 both neural rankers (\texttt{bge-m3} dense 0.0272 and MedCPT
0.0215, nDCG@20 0.1022) outperform lexical ranking (0.0190).
\end{itemize}
This dissociation provides direct empirical evidence that title-heuristic
benchmarks systematically overstate lexical rankers and understate biomedical
neural rankers. Evaluating rankers without an external clinical truth would
have selected the wrong ranking stage for clinical evidence retrieval.

\subsection{ClinVar Independent Truth, Temporal Stratification, and NCBI Variant Engines}
\label{sec:clinvar}

To remove our heuristic rule and provider stack entirely from the ground truth,
we extracted all PubMed citations submitted by clinical laboratories in
\textbf{NCBI ClinVar} \cite{landrum2018clinvar} (removing cross-variant generic
guidelines). Verified ClinVar records exist for 36 of 43 variants, yielding
\textbf{3,275 curated clinical citations} (median publication year 2011; 34\%
from 2015 onward). In parallel, we collected uniform 100-candidate external
baselines across all 43 variants from \textbf{NCBI PubTator~3.0}
\cite{wei2024pubtator3} (43/43 succeeded; mean 91.5 candidates) and
\textbf{NCBI LitVar~2.0} \cite{allot2023litvar2} (resolving 34/43 variants
after 1-letter/3-letter and parenthesized-token normalization; 9 structural,
repeat-expansion, or non-rsID variants such as \emph{HTT} CAG repeat,
\emph{F8} intron-22 inversion, and \emph{SMN1} exon-7 deletion have no dbSNP
identifier and cannot be indexed by LitVar~2.0).

\begin{table*}[t]
\centering
\small
\begin{threeparttable}
\caption{Multi-truth comparison including external NCBI variant engines
(PubTator~3.0, LitVar~2.0) and ClinVar temporal stratification.
SetRecall reported as macro mean; micro hits shown in parentheses.}
\label{tab:clinvar}
\footnotesize
\setlength{\tabcolsep}{4.0pt}
\begin{tabular}{@{}lccccccc@{}}
\toprule
 & \multicolumn{2}{c}{Heuristic (43v)} & \multicolumn{4}{c}{Independent ClinVar Truth (SetRecall)} & Non-EN \\
\cmidrule(lr){2-3}\cmidrule(lr){4-7}\cmidrule(lr){8-8}
System & Frozen (822) & Pooled (1,135) & All (36v, 3,275) & $<$2015 (2,158) & $\ge$2015 (1,114) & $\ge$2020 (33v, 409) & DE/FR (/38) \\
\midrule
M1 PubMed-only & 0.269 & 0.262 & 0.045 (143) & 0.042 & 0.058 & 0.103 & 0 \\
M2 Multi-source (English) & \textbf{0.472} & \textbf{0.505} & 0.064 (180) & 0.065 & 0.071 & 0.072 & 1 \\
M3 +Translation (6 langs) & 0.465 & 0.445 & 0.016 (53)$^{\ddagger}$ & 0.019$^{\ddagger}$ & 0.011$^{\ddagger}$ & 0.010$^{\ddagger}$ & \textbf{34} \\
M4 +Cit.\ graph (nested) & 0.467 & 0.447 & 0.021 (65) & 0.024 & 0.019 & 0.027 & \textbf{34} \\
S3 Hybrid (PubMed rel.+dense) & 0.421 & 0.416 & 0.080 (237) & 0.078 & 0.090 & \textbf{0.158} & 1 \\
PubTator 3.0 (external, 100) & 0.223 & 0.215 & 0.028 (85) & --- & --- & --- & 0 \\
LitVar 2.0 (external, 34/43v) & 0.042 & 0.042 & \textbf{0.097} (237) & --- & --- & --- & 0 \\
\midrule
Union(M4, PubTator 3.0) & \textbf{0.601}$^{**}$ & \textbf{0.575} & 0.044 (135) & --- & --- & --- & \textbf{34} \\
Union(M4, LitVar 2.0) & 0.481 & 0.459 & 0.113 (289)$^{**}$ & --- & --- & --- & \textbf{34} \\
Union(M2, LitVar 2.0) & 0.489 & 0.521 & \textbf{0.149} (388)$^{**}$ & --- & --- & --- & 1 \\
\bottomrule
\end{tabular}
\begin{tablenotes}
\item $^{\ddagger}$: M3 drops significantly below M2 in every temporal stratum
(All: $-0.048$, $p_{\text{Holm}}{=}4.4{\times}10^{-5}$; $\ge$2015: $-0.060$,
$p_{\text{Holm}}{=}2.9{\times}10^{-4}$; $\ge$2020: $-0.062$,
$p_{\text{Holm}}{=}0.004$).
\item $^{**}$: Composition significantly beats its strongest constituent:
Union(M4, PubTator~3.0) vs.\ M4 on 822 ($+0.134$, $p_{\text{Holm}}{=}1.5{\times}10^{-6}$);
Union(M4, LitVar~2.0) vs.\ LitVar~2.0 on ClinVar ($+0.016$, $p_{\text{Holm}}{=}3.5{\times}10^{-4}$);
Union(M2, LitVar~2.0) vs.\ LitVar~2.0 on ClinVar ($+0.053$, $p_{\text{Holm}}{=}2.1{\times}10^{-7}$).
\end{tablenotes}
\end{threeparttable}
\end{table*}

\begin{figure*}[t]
  \centering
  \includegraphics[width=\textwidth]{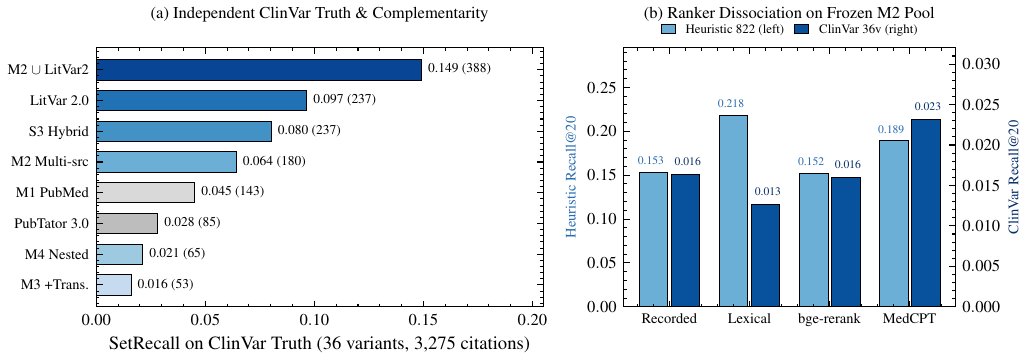}
  \caption{(a)~SetRecall on independent ClinVar truth (36 variants, 3,275
  curated citations; micro hits in parentheses), showing both the M2$\rightarrow$M3
  budget-dilution drop and paradigm complementarity with LitVar~2.0.
  (b)~Two-way ranker dissociation on the identical frozen M2 pool: lexical
  ranking leads on the title-heuristic set, whereas biomedical MedCPT
  significantly beats lexical ranking on ClinVar truth ($p_{\text{Holm}}{=}0.042$).}
  \Description{Two-panel figure comparing ClinVar SetRecall across retrieval
  paradigms and showing two-way ranker dissociation between heuristic and
  ClinVar ground truths on the frozen M2 pool.}
  \label{fig:hardening}
\end{figure*}

Table~\ref{tab:clinvar} and Figure~\ref{fig:hardening}(a) expose three major
findings that reshape our conclusions:

\textbf{1. Negative result on independent ClinVar truth, and why temporal skew
alone is insufficient.} Across all 3,275 ClinVar citations, \textbf{LitVar~2.0
is the strongest single system} (SetRecall 0.097, 237 hits), significantly
outperforming M4 (0.021, 65 hits; $\Delta{=}-0.075$,
$p_{\text{Holm}}{=}1.5{\times}10^{-4}$), while S3 hybrid (0.080, 237 hits) and
English federation M2 (0.064, 180 hits) both exceed PubMed-only M1 (0.045, 143
hits) and PubTator~3.0 (0.028, 85 hits). Although ClinVar citations are older
(median year 2011) than retrieved pools (median 2019--2025), our temporal
stratification \textbf{falsifies pure temporal skew as the sole cause}:
even restricted to post-2020 ClinVar citations (33 variants, 409 papers), M3
still collapses below M2 ($-0.062$, $p_{\text{Holm}}{=}0.004$) and M4 loses to
both M1 ($-0.076$, $p_{\text{Holm}}{=}0.030$) and S3 ($-0.132$,
$p_{\text{Holm}}{=}0.0029$). Channel tracing identifies the exact mechanism:
partitioning a fixed 100-candidate budget across six languages drops \textbf{138
of M2's 180 ClinVar hits} (61 Semantic Scholar, 38 Crossref, 23 PubMed, 10
EuropePMC, 6 PMC) while gaining only 11. Thus, fixed-budget multilingual
splitting starves English clinical channels.

\textbf{2. Opposite strengths across benchmarks.} On the 822-paper heuristic
set (and 1,135-paper pooled set), M4 (0.467) beats PubTator~3.0 (0.223,
$+0.244$, $p_{\text{Holm}}{=}2.2{\times}10^{-6}$) and LitVar~2.0 (0.042; 0.053
even restricted to its 34 resolved variants), and M3/M4 uniquely recover 34/38
non-English German/French papers versus 0/38 for PubTator~3.0 and LitVar~2.0.
No single paradigm dominates every dimension: LitVar~2.0 excels at historical
English nomenclature-normalized retrieval for dbSNP variants, whereas
lit-acquisition excels at broad multi-source recent coverage, non-rsID
structural/repeat variants, and non-English archives.

\textbf{3. Composition beats every single system.} Combining English
multi-source federation with LitVar~2.0 ($\text{Union}(\text{M2},
\text{LitVar~2.0})$) lifts ClinVar recall to \textbf{0.149 (388/3,275)},
significantly exceeding LitVar~2.0 alone by $+0.053$ (+54.6\% relative gain,
$p_{\text{Holm}}{=}2.1{\times}10^{-7}$). Similarly, $\text{Union}(\text{M4},
\text{LitVar~2.0})$ significantly improves ClinVar recall over LitVar~2.0
($+0.016$, $p_{\text{Holm}}{=}3.5{\times}10^{-4}$) while retaining 34/38
non-English papers, and $\text{Union}(\text{M4}, \text{PubTator~3.0})$ reaches
0.601 on the 822-paper set ($+0.134$, $p_{\text{Holm}}{=}1.5{\times}10^{-6}$).

\section{Downstream Components and System Cost}
\label{sec:downstream}

\textbf{Citation gating and seed sensitivity.} Appending raw citation
candidates lowers Precision@Retrieved by $-0.011$ (2 relevant of 299 appended,
0.7\%) and is seed-sensitive across sessions (yielding hits on DMPK/EGFR/PAH in
the archived 2026-08-12 session versus BRCA1/HFE in the primary 43-variant
session). Applying a query-adaptive gate
(keeping only citation items scoring $\ge$ the minimum score among M3's top-20
keyword items, with no gold leakage; Table~\ref{tab:downstream}) eliminates the
precision penalty: \texttt{bge-reranker-v2-m3} gating keeps 12/299 items and
raises Precision@Retrieved by $+0.0103$ ($p_{\text{Holm}}{<}10^{-4}$;
SetRecall $-0.0016$, n.s.), while \textbf{MedCPT gating} keeps 113/299 items,
raises Precision@Retrieved by $+0.0072$ ($+0.0090$ on the pooled set,
$p_{\text{Holm}}{=}3.1{\times}10^{-5}$), and preserves \textbf{both}
citation-only relevant papers (SetRecall $\Delta{=}0.0000$). Expanding
citation seeds from $k{=}1$ to $k{=}3$ and $k{=}5$ top M3 DOIs increases
appended items ($151{\rightarrow}400{\rightarrow}624$) and pooled relevant hits
($2{\rightarrow}3{\rightarrow}6$), but significantly degrades
Precision@Retrieved at every step ($-0.0095$ and $-0.0153$, both
$p_{\text{Holm}}{<}0.001$). Single-seed traversal with reranker gating is
therefore the recommended operating point.

\begin{table}[t]
\centering
\small
\setlength{\tabcolsep}{3.5pt}
\begin{threeparttable}
\caption{Offline citation gating (corrected rerankers, frozen 822 set) and
abstract-level LLM relevance gate (120 balanced papers).}
\label{tab:downstream}
\footnotesize
\begin{tabular}{@{}lcccc@{}}
\toprule
Configuration & Kept Cit. & Recall@20 & Prec@Retr & SetRecall \\
\midrule
M4 nested (unfiltered) & 299/299 & 0.276 & 0.121 & 0.467 \\
M5g (\texttt{bge-reranker} gate) & 12/299 & 0.276 & 0.131$^{**}$ & 0.465 \\
M5g (\textbf{MedCPT} gate) & 113/299 & 0.276 & 0.128$^{**}$ & 0.467 \\
\midrule
\multicolumn{5}{@{}l}{\emph{LLM Relevance Gate (60 pos / 60 neg PubMed abstracts, Qwen2.5-72B):}} \\
\multicolumn{5}{@{}l}{Retained: 96.7\% (58/60 pos, 58/60 neg); FNR 0.033; FPR 0.967; Prec 0.500$\rightarrow$0.500} \\
\bottomrule
\end{tabular}
\begin{tablenotes}
\item $^{**}$: $p_{\text{Holm}}{<}10^{-4}$ vs.\ M4. LLM gate latency:
1,233\,ms/paper, mean 1,650 prompt chars, 0 parse errors.
\end{tablenotes}
\end{threeparttable}
\end{table}

\textbf{LLM relevance gate evaluation.} To replace speculation with
evidence, we evaluated the production relevance-gate prompt on a
variant-stratified balanced sample of 120 candidates with PubMed abstracts
(60 reference-set positives, 60 protocol-rejected negatives). Because the
primary configured endpoint returned HTTP 429 during the test window, the exact
prompt was executed with \texttt{Qwen/Qwen2.5-72B-Instruct} (recorded in the
manifest; 0 parse errors). On abstract-length input, the gate retained 96.7\%
of papers (58/60 positives, FNR 0.033; 58/60 negatives, FPR 0.967), leaving
precision unchanged (0.500 $\rightarrow$ 0.500) at 1,233\,ms/paper. Thus, at
abstract granularity the current prompt behaves as a near pass-through rather
than an effective precision filter and should remain opt-in until validated
with full-text input on the production model.

\textbf{Latency and OA download sanity check.} Mean acquisition wall-clock time
per variant is 4.2\,s for M1, 26.9\,s for M2, 30.1\,s for M3 (median 25.4\,s,
max 69.3\,s), and 2.0\,s for citation traversal (composed full pipeline mean
32.1\,s, median 28.65\,s, p90 44.6\,s; rate-limit dominated, all medians
sub-minute). A small-sample end-to-end download measurement on four variants
(V001--V004, budget 8/provider) fetched 18 OA PDFs out of 187 candidates (9.6\%
OA PDF rate, 20.1\,MB total, 3.99 PDFs/min, peak RSS 85.7\,MB).

\textbf{Reproducibility.} The MIT-licensed toolkit, raw candidate lists,
frozen and pooled reference sets, ClinVar truth, external
PubTator~3.0/LitVar~2.0 lists, MedCPT/bge score caches, the translation prompt
(SHA-256 prefix \texttt{96fe414ab84606dd}), and deterministic regeneration
scripts are publicly available at \url{https://github.com/lanshi17/lit-acquisition}.

\section{Related Work}
\label{sec:related}

\textbf{Biomedical and variant-centric literature tools.} PubMed \cite{pubmed},
EuropePMC \cite{europepmc}, and Semantic Scholar \cite{kinney2023semantic}
anchor biomedical search but remain English-centric with partial overlap.
LitVar \cite{allot2018litvar} and LitVar~2.0 \cite{allot2023litvar2} normalize
variant mentions across PubMed and PMC, and PubTator~3.0
\cite{wei2024pubtator3} adds entity and relation search at the same scale.
Mastermind \cite{mastermind} is proprietary, while Covidence \cite{covidence}
and Rayyan \cite{ouzzani2016rayyan} address screening rather than federated
multi-source acquisition. Our experiments show that variant-normalized
PubMed/PMC services and federated multilingual acquisition are strongly
complementary rather than redundant.

\textbf{Federated search and rank fusion.} Classic meta-search
\cite{selberg1997metacrawler} and open scholarly aggregators (OpenAlex
\cite{priem2022openalex}, DOAJ \cite{doaj}, BASE \cite{base}, CORE \cite{core},
OpenAIRE \cite{openaire}) expose broad metadata; Reciprocal Rank Fusion
\cite{cormack2009reciprocal} combines ranked lists without score calibration.
We treat these repositories as coordinated channels inside a reproducible
acquisition pipeline with normalization, deduplication, and OA retrieval.

\textbf{Neural biomedical retrieval, CLIR, and citation expansion.} Zero-shot
evaluation on BEIR \cite{thakur2021beir} showed that lexical baselines remain
competitive out of domain; MedCPT \cite{jin2023medcpt} trains biomedical
bi-encoders and cross-encoders on 255M PubMed click logs, while BGE-M3
\cite{chen2024bgem3} targets multilingual dense/sparse retrieval. Classic
cross-lingual IR relied on dictionaries or MT \cite{kishida2005technical};
LLMs \cite{brown2020language,kojima2022large} enable zero-shot translation of
short clinical queries. Citation topology \cite{kessler1963bibliographic,small1973co,page1999pagerank,swanson1986fish}
has long supported discovery; we show it requires reranker gating to avoid
diluting list precision.

\section{Discussion and Conclusion}
\label{sec:discussion}

\textbf{Limitations.} Five constraints bound our conclusions:
(i)~\emph{Heuristic reference-set validity}: the 822-paper and 1,135-paper sets
are title-scored and not yet expert-adjudicated; the prepared 225-paper
dual-rater clinical-genetics annotation package (target $\kappa{\ge}0.70$) is
required before making clinical evidence-quality claims (PS3/PVS1).
(ii)~\emph{Single-pass live APIs}: external baselines (2026-08-13), main runs
(2026-08-14), and NCBI PubTator~3.0/LitVar~2.0 runs (2026-12-22) reflect
different API snapshots, and live-API jitter can shift per-variant recall.
(iii)~\emph{Non-English scope}: only German and French carry validated
annotations (18 and 20 papers after backfill); Chinese, Japanese, and Russian
routing remains unbenchmarked.
(iv)~\emph{Relevance gate}: our relevance-gate audit used PubMed abstracts and
a substitute open model (\texttt{Qwen2.5-72B-Instruct}) due to rate limits;
full-text screening on the primary model remains future work.
(v)~\emph{Unbenchmarked engineering layers}: health-aware scheduling and
deduplication precision/recall against pre-dedup raw streams require
instrumentation in future collections.

\textbf{Architectural lessons and conclusion.} Beyond presenting
lit-acquisition as open infrastructure, our multi-truth audit yields four
concrete design principles for biomedical literature acquisition systems.
First, \textbf{separate acquisition coverage from ranking}: multi-source
federation drives set-recall gains ($+0.198$ on 822 papers; $+0.184$ pooled)
that no single-channel neural reranker can recover once papers are missing from
the pool. Second, \textbf{never partition a fixed English budget across
translated languages}: our ClinVar temporal stratification proves that
six-language splitting starves English clinical channels even for post-2020
papers ($-0.062$, $p_{\text{Holm}}{=}0.004$); multilingual channels should
receive an \emph{additive} budget atop an intact English federated pool so
systems keep both high English clinical recall and 34/38 non-English coverage.
Third, \textbf{compose paradigms and match rankers to clinical truth}:
combining English federation with variant-normalized LitVar~2.0 lifts
independent ClinVar recall to 0.149 ($+0.053$ over LitVar~2.0 alone,
$p_{\text{Holm}}{=}2.1{\times}10^{-7}$), and biomedical cross-encoders (MedCPT)
should be preferred over exact-match lexical heuristics or general rerankers
for clinical evidence ranking ($+0.0104$ Recall@20 on ClinVar,
$p_{\text{Holm}}{=}0.042$) and citation gating ($+0.007$ Prec@Retr with zero
recall loss). Fourth, \textbf{validate LLM gates empirically before enabling by
default}: abstract-level LLM gating acted as a 96.7\% pass-through and should
remain opt-in until full-text precision gains are demonstrated. Together, the
open toolkit, frozen multi-truth artifacts, and deterministic evaluation suite
provide a reproducible foundation for clinically validated evidence
acquisition.

\appendix
\section{Single-Channel Baselines, Seed Sensitivity, and Benchmark Scope}
\label{app:details}

Table~\ref{tab:app-sota} summarizes the recorded single-channel SOTA baselines
(S1--S6) against nested M4 on the frozen 822-paper reference set alongside
citation-seed sensitivity ($k{\in}\{1,3,5\}$ top M3 DOIs). Because S1, S2, S5,
and S6 operate strictly over the PubMed M1 candidate pool (mean 80.7
candidates), their SetRecall cannot exceed 0.269 by construction; only S3
(PubMed relevance ranking fused with \texttt{bge-m3} via RRF) expands the pool
to approach M4's SetRecall (0.421 vs.\ 0.467, $p_{\text{Holm}}{=}1.0$). For
citation traversal, increasing seed count from $k{=}1$ to $k{=}5$ raises
pooled relevant hits from 2 to 6 at the cost of a steep, monotonic drop in
Precision@Retrieved ($-0.0153$ at $k{=}5$, $p_{\text{Holm}}{<}10^{-6}$).

\begin{table}[!b]
\centering
\small
\setlength{\tabcolsep}{3.5pt}
\begin{threeparttable}
\caption{Recorded single-channel baselines (S1--S6, 43 variants, frozen 822
set) and multi-seed citation traversal scaling ($k{\in}\{1,3,5\}$).}
\label{tab:app-sota}
\footnotesize
\begin{tabular}{@{}lcccc@{}}
\toprule
Method / Setting & SetRecall & Recall@20 & Rel. & $p_{\text{Holm}}$ \\
\midrule
S1 Dense (\texttt{bge-m3}) & 0.269 & 0.182 & 213 & $3.9{\times}10^{-4}$ \\
S2 Cross-encoder (recorded)\tnote{a} & 0.269 & 0.171 & 213 & $3.9{\times}10^{-4}$ \\
S3 Hybrid (PubMed rel.+dense) & 0.421 & 0.271 & 337 & $1.000$ \\
S4 LLM query expansion & 0.270 & 0.173 & 214 & $3.9{\times}10^{-4}$ \\
S5 Agentic 2-round search & 0.269 & 0.171 & 213 & $3.9{\times}10^{-4}$ \\
S6 Multilingual dense (\texttt{bge-m3}) & 0.269 & 0.181 & 213 & $3.9{\times}10^{-4}$ \\
\textbf{M4 nested (full pipeline)} & \textbf{0.467} & \textbf{0.276} & \textbf{394} & --- \\
\midrule
\multicolumn{5}{@{}l}{\emph{Citation seed sensitivity (appended items; pooled hits; $\Delta$Prec@Retr vs.\ $k{=}1$):}} \\
$k{=}1$ seed (151 appended) & \multicolumn{2}{l}{1 frozen / 2 pooled hits} & --- & --- \\
$k{=}3$ seeds (400 appended) & \multicolumn{2}{l}{1 frozen / 3 pooled hits} & $-0.0095$ & $2.1{\times}10^{-4}$ \\
$k{=}5$ seeds (624 appended) & \multicolumn{2}{l}{3 frozen / 6 pooled hits} & $-0.0153$ & $6.0{\times}10^{-7}$ \\
\bottomrule
\end{tabular}
\begin{tablenotes}
\item S1--S6 $p_{\text{Holm}}$ is SetRecall vs.\ M4; seed $p_{\text{Holm}}$ is
Precision@Retrieved vs.\ $k{=}1$.
\item[a] Affected by the \texttt{rerank\_docs} ordering defect; corrected
offline Recall@20 is 0.175 (Table~\ref{tab:factorial}).
\end{tablenotes}
\end{threeparttable}
\end{table}

\textbf{Unresolved LitVar~2.0 variants and run manifest.} Of the 43 variants,
34 resolved to dbSNP identifiers in LitVar~2.0; the nine unresolved cases
comprise four structural or repeat-expansion alleles (\emph{HTT} CAG repeat,
\emph{F8} intron-22 inversion, \emph{SMN1} exon-7 deletion, \emph{DMPK} CTG
repeat) and five coding-nomenclature variants without automated rsID matching
(\emph{MECP2} c.470C$>$T, \emph{LDLR} c.913G$>$A, \emph{SCN5A} c.5266G$>$A,
\emph{FBN1} c.5788G$>$A, \emph{APP} Swedish c.1780G$>$A). All primary runs
used Python~3.12, \texttt{Qwen/Qwen2.5-72B-Instruct} for translation
(temperature 0.2, \texttt{max\_tokens=1024}, prompt SHA-256 prefix
\texttt{96fe414ab84606dd}), and \texttt{BAAI/bge-reranker-v2-m3} or
\texttt{ncbi/MedCPT-Cross-Encoder} for neural reranking.

\end{document}